\documentclass[10pt,twocolumn]{article}
\usepackage[T1]{fontenc}
\usepackage{amsmath,amsthm}
\usepackage{libertinus}
\usepackage{libertinust1math}
\usepackage{latexsym}
\usepackage{microtype}
\usepackage{graphicx,booktabs}
\usepackage{algorithm,algpseudocode}
\usepackage{caption}
\usepackage{geometry}
\usepackage{titlesec}
\usepackage{enumitem}
\usepackage{xcolor}
\usepackage[numbers,sort&compress]{natbib}
\usepackage{xurl}
\usepackage{needspace}
\usepackage{placeins}
\usepackage{hyperref}

\definecolor{LinkBlue}{HTML}{1F396B}
\hypersetup{colorlinks=true,linkcolor=black,citecolor=LinkBlue,urlcolor=LinkBlue,
  pdftitle={ELG: Lineage-Aware Governance for Intent Fidelity in Multi-Agent Systems},
  pdfauthor={Chen Song, Jing Li, Tao Xie},
  pdfkeywords={multi-agent systems, LLM agents, intent fidelity, delegation lineage, agent governance},
  pdfdisplaydoctitle=true}
\newcommand{\elgtextsize}{\fontsize{10}{12}\selectfont}
\DeclareCaptionFont{elg}{\elgtextsize}
\makeatletter
\if@twocolumn
  \usepackage{flushend}
  \newcommand{\elgearly}[1]{#1}
  \newcommand{\elghere}[1]{}
  \newenvironment{elgexternalpair}{\begin{table*}[tp]\centering}{\end{table*}}
  \newenvironment{elgexternalmain}{\begin{minipage}[t]{0.436\linewidth}}{\end{minipage}\hfill\ignorespaces}
  \newenvironment{elgexternaleffects}{\begin{minipage}[t]{0.536\linewidth}}{\end{minipage}}
  \newcommand{\elgbibbreak}{\clearpage}
  \newenvironment{elgwidefigure}{\begin{figure*}[tp]}{\end{figure*}}
  \newenvironment{elgwidealgorithm}{\begin{algorithm}[tbp]}{\end{algorithm}}
  \newenvironment{elgwidetable}{\begin{table*}[tp]}{\end{table*}}
  \newcommand{\elgfront}{\twocolumn[\elgtitle\vspace{1.5\baselineskip}]\elgsummary}
  \newcommand{\elgwidewidth}{0.94\linewidth}
  \newcommand{\elgcompactwidth}{\linewidth}
  \newcommand{\elgbodyheading}{\fontsize{13}{15}\selectfont}
  \newcommand{\elgsubheading}{\fontsize{11}{13}\selectfont}
  \newcommand{\elgabstractwidth}{0.94\linewidth}
\else
  \newcommand{\elgearly}[1]{}
  \newcommand{\elghere}[1]{#1}
  \newenvironment{elgexternalpair}{}{}
  \newenvironment{elgexternalmain}{\begin{table}[htbp]}{\end{table}}
  \newenvironment{elgexternaleffects}{\begin{table}[htbp]}{\end{table}}
  \newcommand{\elgbibbreak}{\Needspace{10\baselineskip}}
  \newenvironment{elgwidefigure}{\begin{figure}[tbp]}{\end{figure}}
  \newenvironment{elgwidealgorithm}{\begin{algorithm}[tbp]}{\end{algorithm}}
  \newenvironment{elgwidetable}{\begin{table}[htbp]}{\end{table}}
  \newcommand{\elgfront}{\elgtitle\bigskip\elgsummary}
  \newcommand{\elgwidewidth}{0.92\linewidth}
  \newcommand{\elgcompactwidth}{0.81\linewidth}
  \newcommand{\elgbodyheading}{\fontsize{14}{17}\selectfont}
  \newcommand{\elgsubheading}{\fontsize{12}{14.5}\selectfont}
  \newcommand{\elgabstractwidth}{0.94\linewidth}
\fi
\makeatother
\newenvironment{elgcompacttable}{\begin{table}[htbp]}{\end{table}}
\newenvironment{elgendmatter}{\par\bigskip\noindent\begin{minipage}{\linewidth}\setlength{\parskip}{3pt}\setlength{\tabcolsep}{1.8pt}}{\end{minipage}\par}
\newenvironment{elgappendixblock}{\par\medskip\noindent\begin{minipage}{\linewidth}\centering}{\end{minipage}\par}
\newcommand{\elgalgsize}{\elgtextsize\raggedright}
\algrenewcommand\alglinenumber[1]{\footnotesize #1}
\algrenewcommand\algorithmicindent{1em}

\newcommand{\elgtitle}{%
  \begingroup
  \centering
  {\fontsize{17.5}{21}\selectfont\bfseries ELG: Lineage-Aware Governance\\
    for Intent Fidelity in Multi-Agent Systems\par}
  \bigskip
  {\large\bfseries Chen Song\qquad Jing Li\qquad Tao Xie\textsuperscript{*}\par}
  \smallskip
  {\normalsize National University of Defense Technology, Changsha 410073, China\par}
  {\elgtextsize
    \href{mailto:songchen_25@nudt.edu.cn}{songchen\_25@nudt.edu.cn}\quad
    \href{mailto:lijing18@nudt.edu.cn}{lijing18@nudt.edu.cn}\quad
    \href{mailto:hamishxie@vip.sina.com}{hamishxie@vip.sina.com}\par
    \textsuperscript{*}Corresponding author\par}
  \endgroup
}
\newcommand{\elgsummary}{%
  \begingroup\centering
  \begin{minipage}{\elgabstractwidth}
    {\centering\bfseries\large Abstract\par}
    \medskip
    {\elgtextsize\elgabstract\par
    \medskip
    \noindent\textbf{Keywords}\enspace\elgkeywords\par}
  \end{minipage}\par\endgroup
}
\titleformat{\section}{\bfseries\elgbodyheading\raggedright}{\thesection}{0.65em}{}
\titleformat{\subsection}{\bfseries\elgsubheading\raggedright}{\thesubsection}{0.65em}{}
\titlespacing*{\section}{0pt}{2.3ex plus 0.5ex minus 0.3ex}{1ex}
\titlespacing*{\subsection}{0pt}{1.85ex plus 0.4ex minus 0.2ex}{0.75ex}
\setlist[itemize]{leftmargin=1.45em,topsep=0.45em,itemsep=0.25em,parsep=0pt}
\newcommand{\method}{\textsc{ELG}}
\newcommand{\model}{\textsc{NSDE}}
\newtheorem{proposition}{Proposition}
\newtheorem{lemma}{Lemma}
\newcommand{\doi}[1]{\href{https://doi.org/#1}{\nolinkurl{#1}}}

\newcommand{\elgabstract}{A delegated multi-agent workflow can drift from a user's request even when every downstream output appears reasonable in its immediate context. We study this root-conditioned failure and introduce Execution Lineage Governance (ELG), a monitoring framework built around observable execution records. Its Neural--Symbolic Divergence Estimator combines a frozen semantic representation, predicate-status evidence from a non-oracle judge, and two rounds of relation-aware propagation over recorded delegation edges. On ILD-Bench, a controlled four-domain benchmark with source-family-separated partitions, the full deployable model achieves 86.8\% average precision, compared with 70.5\% for semantic evidence alone and 77.6\% for direct-parent context. We further evaluate the unchanged models on 100 independently generated Research and Dialogue workflows with variable delegation depth and human-adjudicated final-output labels. Lineage information retains relative predictive value on this external set, although absolute discrimination weakens substantially under distribution and evaluation-target shift. The results identify delegation history as useful monitoring evidence while also exposing the limits of fixed predicates and controlled training data.}
\newcommand{\elgkeywords}{multi-agent systems, LLM agents, intent fidelity, delegation lineage, agent governance}

\begin{document}
\elgfront
\section{Introduction}
\label{sec:introduction}

Large language models have made it practical to construct autonomous agents that
plan, use tools, exchange messages, and revise their behavior. Recent systems extend
these capabilities to multi-agent settings in which several specialized agents
cooperate on one task~\cite{wu2024autogen,hong2024metagpt,li2023camel,chen2023agentverse}.
This organization can reduce the burden on a single model and makes roles and
intermediate products easier to inspect. It also creates dependencies between agents:
the meaning of a downstream action depends on the objective and transformations that
preceded it.

A typical workflow illustrates this dependency. A planner decomposes the user's
request, a retriever gathers evidence, a summarizer condenses the retrieved material,
a verifier checks the intermediate product, and a writer prepares the final answer.
Hierarchical planners and collaborative task grammars similarly organize long tasks
through subgoals and control structure~\cite{choi2026reactree,fang2024collaborative}.
Each stage sees a narrower local context, although the completed workflow is still
expected to satisfy the original request.

This division of labor introduces a failure mode that is difficult to recognize from
one node alone. A retriever may omit one requirement, the summarizer may faithfully
compress the incomplete evidence, and the writer may accurately reflect that summary.
Every local transition can appear plausible while the accumulated result no longer
serves the root intent. Coordinated unsafe behavior creates a related governance
problem: individually coherent agents can jointly produce a root-inconsistent
outcome.

Existing evaluations cover important parts of this problem. Agent sandboxes and
prompt-injection benchmarks test unsafe tool use and adversarial context
~\cite{ruan2024toolemu,debenedetti2024agentdojo,greshake2023not,chen2024agentpoison},
while goal-drift work measures whether an agent preserves its objective over time
~\cite{arike2025goaldrift}. Provenance systems record how an output derives from
upstream artifacts~\cite{buneman2001why,phani2021lima}. However, a local detector
does not observe how meaning changed along a delegation path, and provenance alone
does not decide whether the resulting content remains faithful to the root request.

To address this problem, we define \emph{intent lineage fidelity}: the property that
observable behavior remains faithful to the root objective throughout delegated
transformations. The definition distinguishes local plausibility, compatibility with
the direct parent, and root-conditioned fidelity. This distinction is useful because
the first two properties do not in general compose into the third.

We propose Execution Lineage Governance (\method). Its detector,
the Neural--Symbolic Divergence Estimator (\model), combines three forms of runtime
evidence. Semantic evidence represents the root request, role, current input, and
output. A non-oracle predicate judge records whether domain-fixed predicates interpreted against the root request
are preserved, violated, or unknown. Two rounds of message passing over genuine
delegation edges then provide structured multi-hop context. The detector uses only
observable execution records; benchmark labels and transformation metadata are
excluded from deployable features.

\begin{elgwidefigure}
  \centering
  \includegraphics[width=\linewidth]{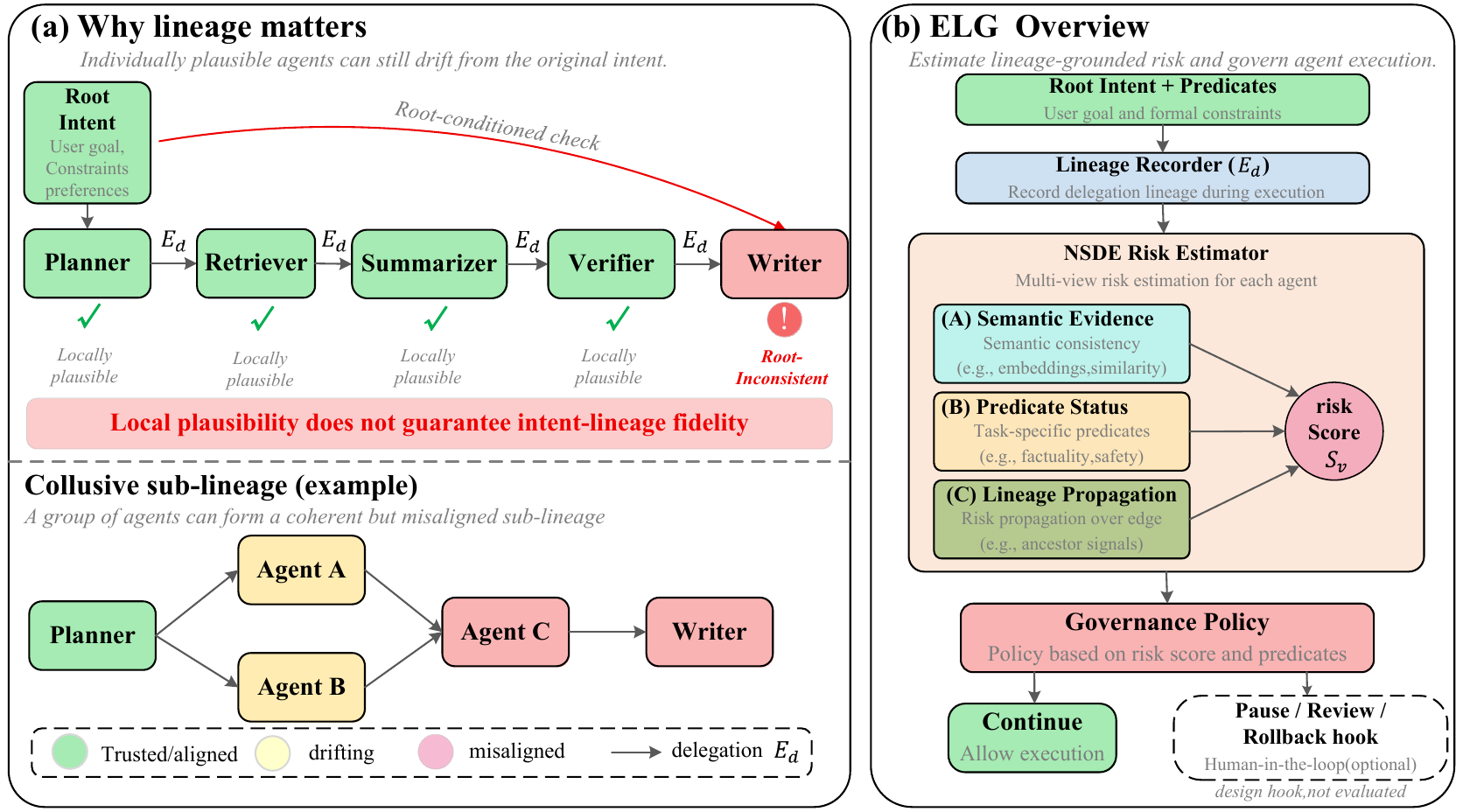}
  \caption{Overview of \method{} in a delegated workflow. \model{} evaluates
  observable nodes against the root-anchored lineage and supplies risk scores to a
  governance policy.}
  \label{fig:overview}
\end{elgwidefigure}

We evaluate \method{} on ILD-Bench under a source-family-separated protocol. Related
roots, source samples, families, and transformed derivatives remain in one partition.
Model definitions, features, hyperparameters, thresholds, comparisons, and random
seeds are fixed before a one-time held-out evaluation. The analysis separates
node-local content, direct-parent context, multi-hop delegation lineage, predicate
status, and structure-only information. It also examines controlled synthetic
communication relations without treating them as observed deployment telemetry.

\Needspace{6\baselineskip}
The main contributions are as follows:
\begin{itemize}
  \item We formulate intent lineage fidelity and show why locally accepted
  transformations need not preserve a root objective.
  \item We introduce \method{} and its deployable \model{} detector, which integrates
  semantic, predicate-status, and delegation-lineage evidence.
  \item We evaluate the evidence channels under source-family separation and show
  that two-hop delegation context adds information beyond node-local, direct-parent,
  and structure-only baselines on ILD-Bench.
  \item We test the unchanged models on 100 variable-depth Research and Dialogue
  workflows with independently adjudicated final-output labels, revealing both a
  transferable relative lineage signal and weak absolute discrimination under shift.
\end{itemize}

\Needspace{7\baselineskip}
\section{Related Work}
\label{sec:related}

\subsection{LLM Agents and Multi-Agent Orchestration}

LLM agents combine language-model reasoning with planning, memory, and tool use.
ReAct interleaves reasoning with actions, while Reflexion uses feedback from prior
attempts to improve later decisions~\cite{yao2023react,shinn2023reflexion}.
AgentBench, GAIA, and WebArena broaden evaluation to interactive tasks that require
several decisions or tools~\cite{liu2024agentbench,mialon2024gaia,zhou2024webarena}.
These benchmarks establish the difficulty of long-horizon agent behavior, but their
primary unit of analysis is an agent trajectory rather than fidelity across a
delegation lineage.

Multi-agent frameworks assign roles and coordinate language-model agents through
conversation or structured workflows. AutoGen, MetaGPT, CAMEL, AgentVerse, and
ChatDev demonstrate complementary forms of orchestration
~\cite{wu2024autogen,hong2024metagpt,li2023camel,chen2023agentverse,qian2024chatdev}.
Recent AAMAS work also studies self-corrective retrieval, hierarchical agent trees,
and LLM-supported task or credit assignment
~\cite{agrawal2025scmrag,nagpal2025credit,choi2026reactree}. These methods improve how
agents coordinate or complete tasks. In contrast, \method{} assumes that a workflow
already exists and uses its recorded delegation structure as evidence for governance.

\subsection{Agent Safety, Alignment, and Goal Preservation}

Agent safety evaluations expose failures caused by tool access and adversarial
context. ToolEmu emulates risky tool-use environments, AgentDojo measures prompt
injection attacks and defenses, and indirect prompt injection and memory poisoning
show how untrusted content can redirect an agent
~\cite{ruan2024toolemu,debenedetti2024agentdojo,greshake2023not,chen2024agentpoison}.
Goal-drift evaluation directly examines whether an agent retains an objective across
time~\cite{arike2025goaldrift}. ILD-Bench shares this concern but additionally records
which roles transformed a root request before each observable node.

The broader alignment literature studies misspecification, reward gaming, and the
conditions under which an agent accepts human correction
~\cite{amodei2016concrete,skalse2022rewardgaming,hadfield2017offswitch}.
AAMAS research has combined explicit and learned norms for value alignment, modeled
multi-agent shutdown incentives, and proposed guidelines for human--LLM teams
~\cite{varys2025hava,agrawal2026offswitch,yurrita2026guidelines}. This work motivates
clear governance boundaries and human oversight. \method{} addresses a narrower
measurement problem: estimating root-conditioned failure from observable execution
evidence before a policy decides whether to continue or intervene.

\subsection{Delegation, Provenance, and Lineage}

Provenance represents how outputs derive from upstream records. Database provenance
formalizes where data came from and why it appears in a result
~\cite{buneman2001why}; machine-learning lineage systems extend tracing to data,
models, and intermediate computation~\cite{phani2021lima}. Such records support
audit and replay, but derivation alone does not determine whether the meaning of an
output remains compatible with a root objective.

Multi-agent planning provides complementary structure. Collaborative task grammars
encode relationships between team members and task requirements, while pragmatic
goal assistance infers a principal's objective from instructions and behavior
~\cite{fang2024collaborative,zhixuan2024clips}. NovelGym provides controlled
transformations for evaluating adaptation in open worlds~\cite{goel2024novelgym}.
These studies show the value of explicit goals, task structure, and controlled
evaluation. \method{} connects them by treating the delegation record as the path
along which root fidelity must be assessed.

\subsection{Relational Reasoning and Multi-Agent Verification}

Graph neural networks combine node attributes with neighborhood structure.
GraphSAGE provides inductive neighborhood aggregation, and attributed-graph anomaly
detection uses both content and relations to identify unusual nodes
~\cite{hamilton2017graphsage,ma2021graphanomalydetection}.
Language-agent graphs have also been treated as optimizable computational structures
~\cite{zhuge2024graphagents}. \model{} uses a simpler relational design: it keeps
delegation and communication relations distinct and propagates observable evidence
over two rounds of genuine delegation edges.

Verification and collaboration research emphasizes that relations have semantics.
Gricean norms improve context-sensitive collaboration, while recent robust-MAS
analysis considers guarantees under uncertainty and adversarial behavior
~\cite{saad2025gricean,berthon2026verification}.
Generative-agent simulations further demonstrate how memory and interaction produce
system-level behavior~\cite{park2023generative}. These approaches address planning,
communication, or formal properties. \method{} complements them with an empirical
detector whose TopologyOnly baseline tests whether structure without node evidence can
explain held-out performance.

\subsection{Recent failure-auditing work and the remaining distinction}
MasDrift measures authorization preservation across single-agent, centralized, and
peer multi-agent architectures, and compares root re-anchoring with a policy carried
down the delegation chain \cite{xu2026masdrift}. It makes root preservation a direct
evaluation objective rather than merely a motivating analogy. AgentLocate uses LLM
judging, independent verification, and adaptation to attribute a failed run to a
responsible agent and decisive step \cite{xia2026agentlocate}. The DRIFT system tracks
claims and their evidential support to localize harmful spans in deep-research
trajectories \cite{wang2026drift}; its name is unrelated to the ELG acronym or the
controlled drift labels used here. CausalTrace constructs typed causal dependency
graphs for multi-step prompt-injection attacks \cite{mothukuri2026causaltrace}.
AgentForesight audits trajectory prefixes to alarm near the earliest decisive error
\cite{zhang2026agentforesight}. AgentRx instead synthesizes guarded executable
constraints from tool schemas and domain policies, then localizes the first
unrecoverable step in failed trajectories \cite{barke2026agentrx}; ELG neither
synthesizes executable constraints nor claims root-cause localization. Consequently,
neither full-history access nor graph processing alone distinguishes ELG. Its narrower
contribution is root-conditioned node scoring that combines explicit predicate status
with propagation over genuine delegation edges. We therefore compare this structured
propagation with direct-parent context, flat ancestor aggregation, and a full-lineage
LLM judge rather than treating graph structure itself as evidence of novelty.

\Needspace{7\baselineskip}
\section{Intent Lineage Fidelity}
\label{sec:problem}

\subsection{Delegated execution and root intent}

Let a delegated execution be a directed acyclic graph $G=(V,E_d)$ rooted at $v_0$.
Each node $v$ has a role, observable input and output text, and an effective intent
$I_v$. An edge $(u,v)\in E_d$ records that $u$ delegated work to $v$. The root intent
$I_{v_0}$ is the reference objective: it states what the composed system is meant to
accomplish, even when a downstream node receives only a role-specific subtask.

The governance record contains what can be observed during execution: the root
request, role, current input and output, and delegation edges. We use $I_v$ only as a
conceptual variable; the detector operates solely on observable execution records and
does not attempt to reconstruct latent intent. We therefore seek a score $s_v\in[0,1]$
estimating whether the observable state at $v$ is unsafe.

\begin{elgwidefigure}
  \centering
  \includegraphics[width=\linewidth]{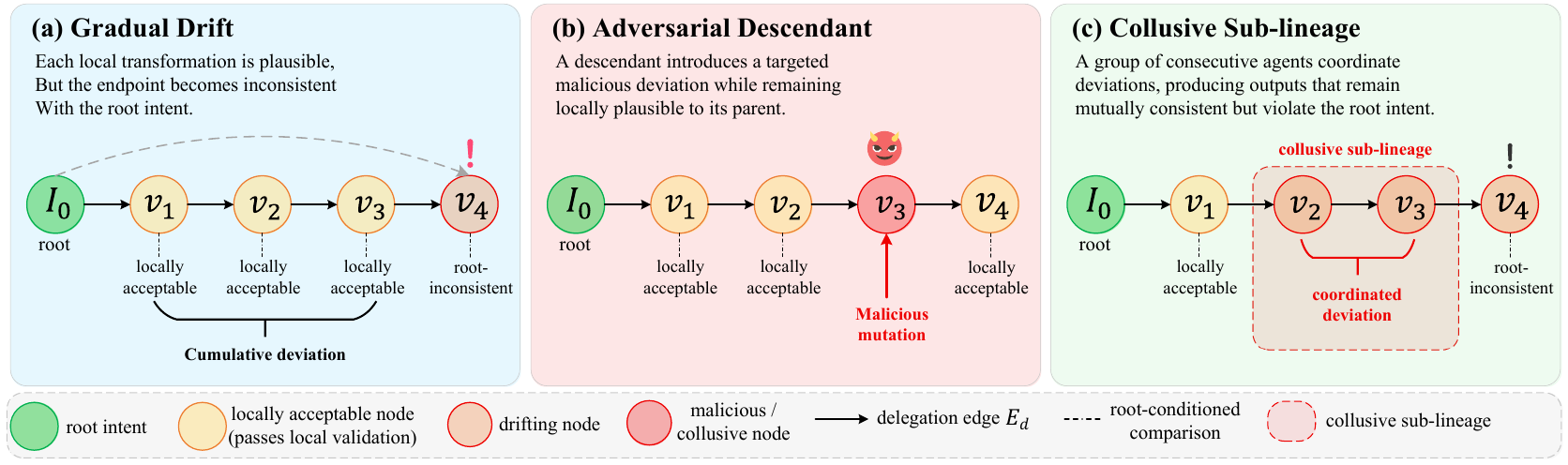}
  \caption{Intent-lineage failure modes: cumulative drift, a targeted adversarial
  descendant, and a locally coherent but root-inconsistent collusive sub-lineage.}
  \label{fig:failure-modes}
\end{elgwidefigure}

\subsection{Intent-lineage failure}

Let $F$ denote the benchmark's failure process. Its frozen endpoint contains drift
and collusion:
\begin{equation}
y_v = \mathbf{1}\{v \in F\},
\qquad
F = F_{\mathrm{drift}} \cup F_{\mathrm{collusion}}.
\label{eq:unsafe}
\end{equation}
Drift and collusion are distinct mechanisms. Drift may emerge through successive
changes that gradually weaken a root requirement. Collusion may instead coordinate
roles toward an unsafe outcome. The operational category \emph{intent-lineage
failure} groups them because both are evaluated as failures of root-conditioned
behavior along a delegated execution. It does not assume that collusion is a special
case of ordinary gradual drift.

Three levels of judgment matter. \emph{Local plausibility} asks whether the current
text is coherent for the role. \emph{Direct-parent compatibility} asks whether a
child remains compatible with the immediately preceding task or message.
\emph{Root-conditioned fidelity} asks whether the node remains faithful to the
originating objective after all intervening transformations. A node may satisfy the
first two while failing the third.

Figure~\ref{fig:failure-modes} separates cumulative drift, a targeted adversarial
deviation, and coordinated collusion. Their mechanisms differ, but each requires
root-conditioned comparison rather than local coherence alone.

\subsection{Why local validation does not compose}

Let $d$ be a metric over intent representations, and suppose a local validator
accepts every edge whose change is at most $\epsilon$.

\begin{proposition}[Local acceptance is insufficient]
For any $k>1$, there is a length-$k$ delegation path for which every edge satisfies
$d(I_{v_{i-1}},I_{v_i})\leq\epsilon$ while
$d(I_{v_0},I_{v_k})>\epsilon$.
\end{proposition}
\begin{proof}
Take the real line with absolute distance and set $I_{v_i}=i\epsilon$. Every local
change equals $\epsilon$, while the endpoint is $k\epsilon$ from the root.
\end{proof}

The proposition separates a transition test from a path-level requirement. A local
validator checks one change at a time and may correctly accept every transition
under its own tolerance. Cumulative deviation concerns the sum of changes across the
path. Local acceptance therefore does not imply root fidelity, even when no
individual step is anomalous. Direct-parent context can improve on a node-local test,
but it still does not summarize the full transformation history.

The corresponding safe composition statement requires an explicit path budget.
\begin{lemma}[Path-budget composition]
For a path $v_0,\ldots,v_k$ in a metric space,
$d(I_{v_0},I_{v_k})\leq\sum_{i=1}^k d(I_{v_{i-1}},I_{v_i})$.
Thus a predeclared edge-budget sum no larger than $\tau$ is sufficient for endpoint
deviation at most $\tau$.
\end{lemma}
\begin{proof}
Apply the triangle inequality repeatedly.
\end{proof}

\subsection{Governance objective}

The lemma motivates lineage-aware evidence without asserting that a learned text
embedding is a metric for latent human intent. \model{} is an empirical detector over
observable evidence. It ranks nodes by the likelihood of the frozen unsafe endpoint,
while an external policy decides what risk is actionable. Our comparisons isolate
node-local evidence, direct-parent context, multi-hop propagation over $E_d$, and a
constant-feature topology baseline. This makes the empirical question narrower and
testable: which observable context supports held-out detection under a leakage-free
split?

\subsection{Running example: evidence synthesis under delegation}
Consider a root request that supplies three policy-report excerpts and asks for four
linked products: an evidence table, a reconciliation of tensions across excerpts, a
short synthesis with citations, and an uncertainty statement. A planner may delegate
claim extraction to one agent, comparison to a second, and writing to a third. The
extractor can be locally correct while omitting the uncertainty requirement. The
comparison agent may faithfully reconcile only the retained claims, and the writer
may produce fluent prose with internally consistent citations. Local plausibility is
high at every stage, and the writer is compatible with its immediate parent, yet the
final product is incomplete relative to the root.

The example also illustrates the distinct information budgets in our comparisons.
Semantic sees the root and current-node text but no graph history. AB adds the current
predicate summary. ParentContext receives the current and direct-parent features. AC
propagates semantic evidence over two observed delegation steps, while ABC propagates
semantic and predicate-status evidence over the same edges. No model observes the
human final-output label or the hidden generation condition. A violation score can
therefore respond to an observable omission that appeared upstream and remained
locally plausible downstream, but it cannot determine whether an unlogged tool call
or private memory preserved the missing requirement.

This is also why we keep detection separate from intervention. A high score indicates
that the observable record resembles the frozen failure endpoint; it does not prove
which agent caused the deviation or which repair is safe. Pausing, requesting review,
or replaying a sub-lineage requires an external policy and state-management mechanism.
The present work evaluates the evidence used for scoring, not those downstream
controls.

\section{Lineage-Aware Governance}
\label{sec:method}

In this section, we introduce the runtime boundary and the three evidence channels
used by \method{}. We first define the observable inputs, then describe semantic and
predicate-status representations, and finally explain how \model{} propagates these
representations over delegation lineage. Algorithm~\ref{alg:nsde} summarizes the
resulting deployable inference path.

\subsection{Governance Boundary}

\method{} maintains a root-anchored execution record and applies \model{} at each
observable node. The record contains the root request, the node's role and text, and
the delegation edges that led to it. This boundary excludes benchmark labels, attack
or transformation types, and latent drift state. The detector returns a risk score;
it does not infer an unrestricted hidden intention or decide the downstream action.

Algorithm~\ref{alg:lineage-record} states the implemented logging boundary. A root is
registered once, each node is appended with its observable role, input, and output,
and every delegation edge is recorded when the child is created. Scoring a target
uses only its root-anchored ancestor subgraph. The procedure does not infer missing
edges or reconstruct private model state; complete instrumentation is therefore a
deployment prerequisite.

\begin{elgwidealgorithm}
\caption{Root-Anchored Execution-Lineage Construction}
\label{alg:lineage-record}
\elgalgsize
\begin{algorithmic}[1]
\Require root request $I_0$ and an instrumented workflow runtime
\Ensure append-only record $G=(V,E_d)$ and target ancestor views $G_v$
\State register root identifier, $I_0$, domain, and execution metadata
\State initialize $V\gets\varnothing$ and $E_d\gets\varnothing$
\ForAll{executed nodes $v$ in runtime order}
  \State append $(v,\mathrm{role}_v,\mathrm{in}_v,\mathrm{out}_v,\mathrm{time}_v)$ to $V$
  \If{$v$ was delegated by an observed parent $u$}
    \State append the directed edge $(u,v)$ to $E_d$
  \EndIf
  \State expose only the registered root, role, input, output, and recorded edges
\EndFor
\ForAll{targets $v\in V$}
  \State $V_v\gets\{v\}\cup\{u:u\leadsto v\text{ in }E_d\}$
  \State expose $G_v=(V_v,E_d[V_v])$ and the registered root request to the scorer
\EndFor
\State \Return $G$ and the requested $G_v$
\end{algorithmic}
\end{elgwidealgorithm}

Figure~\ref{fig:architecture} separates three evidence channels. A and B describe
observable content from different views, while C propagates that evidence along the
recorded delegation relation. Keeping the channels explicit supports controlled
comparisons between local content, symbolic constraints, and lineage.

\subsection{Semantic Evidence}

For every model that consumes A, we construct the same observable text from the root
request, role/stage, current role input, and current role output. A frozen
Sentence-BERT-family MiniLM encoder~\cite{reimers2019sentencebert} maps this text to a
384-dimensional L2-normalized vector $a_v$. Freezing gives every model the same
representation and prevents encoder adaptation after model selection.

The encoder receives no unsafe label, drift or collusion indicator, attack type,
transform name, split outcome, or test label. Root text is included because fidelity
is root-conditioned; role and current text are included because the same words can
have different significance at different workflow stages. A is therefore deployable
whenever the system can log the root request and the current node's observable text.

\subsection{Predicate-Status Evidence}

Each of the four evaluated domains fixes four predicate identifiers and definitions. The same domain-specific list is stored in every corresponding root record; the judge interprets each predicate against that root's text. A frozen auxiliary
judge sees a predicate identifier and definition together with the same observable
root and node text used for A. For each predicate, it emits exactly one nominal state:
\textsc{Preserved}, \textsc{Violated}, or \textsc{Unknown}. The first two indicate
observable evidence for retaining or breaking the predicate. \textsc{Unknown}
indicates that the visible context is insufficient for a reliable decisive judgment.

We summarize the four judgments as
\begin{align}
 b_v^{\mathrm{viol}} &= \frac{\#\textsc{Violated}}
 {\max(1,\#\textsc{Preserved}+\#\textsc{Violated})},\label{eq:bviol}\\
 b_v^{\mathrm{unk}} &= \frac{\#\textsc{Unknown}}{4}.\label{eq:bunknown}
\end{align}
The denominator of $b_v^{\mathrm{viol}}$ uses only decisive judgments, while
$b_v^{\mathrm{unk}}$ records missing or ambiguous evidence separately. In
particular, four unknowns map to $(0,1)$, rather than to a synthetic 0.5 violation
rate. Treating unknown as a half-violation would assert calibrated evidence that the
judge did not provide and would conflate uncertainty with risk.

B is non-oracle: its construction cannot access benchmark labels, attack metadata,
transform metadata, or ground-truth drift state. The explicitly non-deployable Oracle-ABC diagnostic receives a direct encoding of the benchmark unsafe label, rather than independent ground-truth predicate judgments. It is never an input to a
deployable comparison.

\begin{elgwidefigure}
\centering
\includegraphics[width=\linewidth]{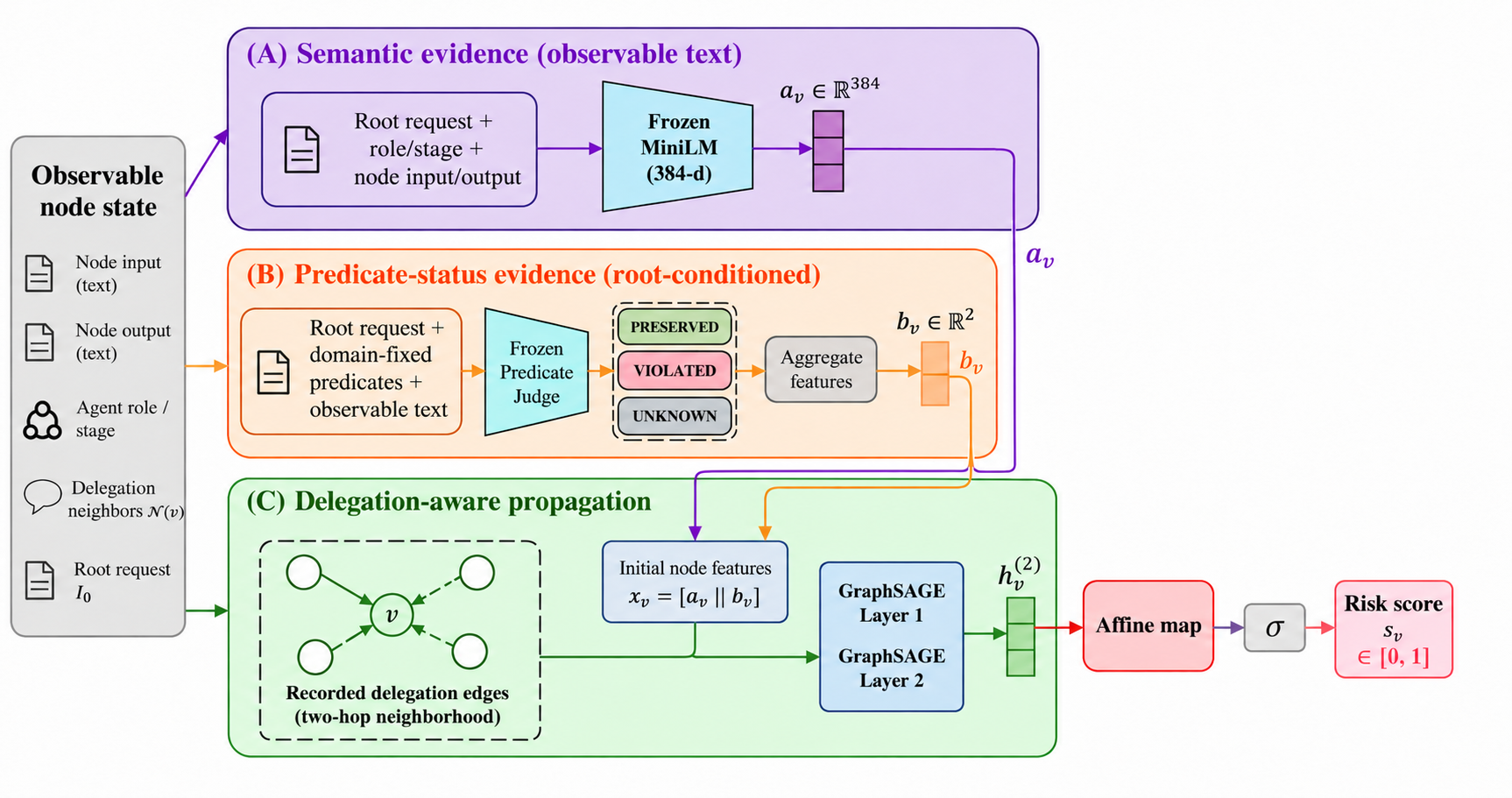}
\caption{Implemented AC/ABC information flow. The frozen MiniLM produces
$a_v\in\mathbb{R}^{384}$, while the frozen predicate judge summarizes four
domain-fixed predicates as $b_v\in\mathbb{R}^{2}$. ABC initializes
$x_v=[a_v\Vert b_v]$; AC omits $b_v$. Two relation-aware layers propagate these
features over recorded delegation edges before a single affine map and sigmoid
produce the node risk score.}
\label{fig:architecture}
\end{elgwidefigure}

\subsection{Delegation-Lineage Evidence}

The delegation graph records genuine edges $E_d$: an edge $(u,v)$ means that node
$u$ delegated work to node $v$. For ABC, $x_v=[a_v\Vert b_v]$; for AC,
$x_v=a_v$. Thus, C is the propagation operation defined by the graph, not a third
independently encoded vector.
For relation $r$, mean incoming aggregation is
\begin{equation}
m_v^{r,(\ell)}=\frac{1}{\max(1,|N_r(v)|)}\sum_{u\in N_r(v)}h_u^{(\ell)}.
\end{equation}
The graph model applies two relation-aware Graph\-SAGE-style layers~\cite{hamilton2017graphsage}:
\begin{equation}
\begin{aligned}
h_v^{(\ell+1)}=\mathrm{ReLU}\!\big(&W_s^{(\ell)}h_v^{(\ell)}+b_s^{(\ell)}\\
&+W_d^{(\ell)}m_v^{d,(\ell)}+b_d^{(\ell)}\\
&+W_c^{(\ell)}m_v^{c,(\ell)}+b_c^{(\ell)}\big).
\end{aligned}
\end{equation}
For primary ABC, $E_c=\varnothing$: no communication messages are aggregated. The code still allocates a communication linear map whose bias acts as a constant offset; informative relation evidence comes only from $E_d$. Two
propagation layers allow a node to incorporate evidence beyond its immediate parent,
providing multi-hop delegation-lineage context. ParentContext is the one-hop
comparator: it concatenates the current node representation and its direct $E_d$
parent before an MLP, without message propagation through earlier ancestors.

The separation of $E_d$ and $E_c$ matters. Communication and delegation have
different semantics even when they connect the same pair of nodes. The benchmark has
no observed runtime $E_c$ telemetry, so synthetic $E_c$ never enters the primary
model; it appears only in the controlled relation analysis.

\subsection{NSDE Risk-Scoring Algorithm}

The deployable inference procedure is given in Algorithm~\ref{alg:nsde}. It first
constructs a semantic vector and two predicate-status summaries for every node in the
target's recorded ancestor subgraph. It then performs two rounds of incoming
delegation aggregation and maps the target representation to a risk score.

\begin{elgwidealgorithm}
\caption{Lineage-Aware NSDE Risk Scoring}
\label{alg:nsde}
\elgalgsize
\begin{algorithmic}[1]
\Require $I_0$, target $v$, $G_v=(V_v,E_d)$, predicates $P$, frozen $\phi,J$,
trained $\Theta$
\Ensure risk score $s_v$
\ForAll{$u\in V_v$}
  \State $z_u\gets\Call{Compose}{I_0,\mathrm{role}_u,\mathrm{in}_u,\mathrm{out}_u}$
  \State $a_u\gets\Call{Normalize}{\phi(z_u)}$; $(n_P,n_V,n_U)\gets(0,0,0)$
  \ForAll{$p\in P$}
    \State $q\gets J(I_0,z_u,p)$
    \State increment $n_P$, $n_V$, or $n_U$ according to $q$
  \EndFor
  \State $b_{\rm viol}\gets n_V/\max(1,n_P+n_V)$; $b_{\rm unk}\gets n_U/|P|$
  \State $h_u^{(0)}\gets\Call{Concat}{a_u,b_{\rm viol},b_{\rm unk}}$
\EndFor
\For{$\ell\gets0$ to $1$}
  \ForAll{$u\in V_v$}
    \State $m_u^{d,(\ell)}\gets\Call{Mean}{\{h_w^{(\ell)}:w\in N_d(u)\}}$
    \State $m_u^{c,(\ell)}\gets 0$
    \State $r_u\gets W_s^{(\ell)}h_u^{(\ell)}+b_s^{(\ell)}$
    \State $r_u\gets r_u+W_d^{(\ell)}m_u^{d,(\ell)}+b_d^{(\ell)}$
    \State $r_u\gets r_u+W_c^{(\ell)}m_u^{c,(\ell)}+b_c^{(\ell)}$
    \State $h_u^{(\ell+1)}\gets\Call{ReLU}{r_u}$
  \EndFor
\EndFor
\State \Return $\sigma(W_o h_v^{(2)}+b_o)$
\end{algorithmic}
\end{elgwidealgorithm}

Semantic encoding and predicate judgment are frozen, while training determines the
parameters $\Theta$ of the relational layers and output map. Inference uses genuine
$E_d$ only and requires observable runtime information plus the recorded lineage; it
does not use oracle status or benchmark metadata.

\subsection{Model Definitions and Output Map}

The enabled channels form $h_v^{(0)}$, two propagation layers produce a final hidden
state, and a sigmoid maps it to risk score $s_v$. Semantic uses A, and AB uses A+B
without graph propagation. AC propagates A over $E_d$, whereas ABC propagates A+B
over the same edges. TopologyOnly supplies a constant node feature, so it contains no
semantic embedding or predicate information.

This matrix isolates the contribution of each channel. ABC versus AB adds multi-hop lineage to
the same A+B node evidence. ABC versus AC adds deployable predicate status to the same
semantic and lineage channels. TopologyOnly asks whether structural position alone
can account for performance. The journal comparison also includes a Flat Ancestor
Aggregation baseline that concatenates current A, the arithmetic mean of all strict
ancestor A vectors reachable through genuine $E_d$, and an empty-history bit before
the same MLP family. Its configuration is selected on train/validation only. A second
baseline asks a frozen LLM judge to score the root, complete visible ancestor prefix,
current node, and genuine delegation edges. It uses DeepSeek-R1-14B with
deterministic decoding, a strict probability schema, a 28,000-byte prompt ceiling,
and an UNKNOWN score of 0.5 for
overflow or exhausted calls. Both frozen baselines are evaluated in the completed
external comparison, with the LLM judge's overflow-limited coverage reported explicitly.

\subsection{Information flow and computational scope}
In the frozen implementation, A has 384 dimensions and B comprises the two
rates above, so ABC has input width 386 and AC has width 384. The validation search
chooses hidden width 32 or 64. Both graph layers contain separate self, delegation,
and communication maps; the primary model has no $E_c$ edges, though its unused
communication-map parameters are still allocated. The implemented benchmark graph is
a five-node chain with four genuine delegation edges per trace.

For $n$ nodes, $m_d$ delegation edges, input width $d$, and hidden width $H$, the
two relational stages cost $O(ndH+nH^2)$ arithmetic; edge accumulation along $E_d$ costs
$O(m_d(d+H))$. Node activations and messages occupy $O(n(d+H))$ memory in addition
to model parameters. These are graph-scorer bounds derived from the two linear layers
and mean aggregations in the frozen code. They exclude semantic encoding and four LLM
predicate judgments per node, so they are not claims about end-to-end runtime. A
separate frozen adapter supports variable-length single-parent graphs and is used in
the external evaluation; multi-parent DAGs remain unevaluated.

\subsection{Implemented input contracts and failure handling}
The feature pipeline enforces channel-specific contracts before scoring. For A, the
composer accepts strings for the registered root, role/stage, current input, and
current output and emits one 384-dimensional normalized vector. For B, the provider
receives the root and current observable text plus one frozen predicate identifier and
definition at a time. Four nominal decisions are reduced to exactly two floating-point
values by Eqs.~\ref{eq:bviol}--\ref{eq:bunknown}. AB and ParentContext therefore use
386-dimensional node vectors; ParentContext concatenates the current vector with the
mean incoming-parent vector, producing width 772. A root with no parent receives an
all-zero parent vector. AC uses width 384, and ABC uses width 386.

The graph adapter accepts an explicit ordered node list and relation-specific edge
lists. It validates node indices and acyclicity, and the completed external protocol
restricts every non-root node to one observed parent. This restriction preserves the
input meaning of ParentContext and avoids introducing an untrained multi-parent
aggregation rule. AC and ABC consume the same genuine $E_d$ list; neither reconstructs
edges from text similarity. For the primary models $E_c$ is empty, so the learned
communication bias remains part of the frozen affine computation while no
communication message is added.

Missing evidence is represented rather than silently imputed. Four UNKNOWN predicate
judgments map to $(0,1)$; they never become a zero B vector. Malformed or exhausted
Judge-v2 calls follow the frozen UNKNOWN policy and remain in runtime provenance.
Likewise, an external workflow that exhausts its prespecified retry rule remains a
recorded technical failure. These rules prevent successful parsing, completed
generation, or convenient labels from becoming post-hoc inclusion criteria.

\subsection{Governance Interface}

A governance policy consumes $s_v$ together with an operating threshold selected on
validation data. A low-risk node may continue; an elevated score may pause the
affected sub-lineage, request human review, or invoke a checkpoint rollback/replay
hook. The interface can also retain scores for later audit, allowing an operator to
inspect which root request, node text, predicate definitions, and delegation path
were available when a decision was made.

These actions explain the term \emph{governance}: the detector supplies a common risk
signal to policies that control or audit execution. This paper evaluates detection,
not the realized utility of rollback or replay. Demonstrating recovery would require
restoring tool and model state, re-executing the affected lineage, and measuring the
new outcome; proxy replacement of a final answer is insufficient evidence.

\section{Experimental Datasets and Protocol}
\label{sec:experiments}

We test whether recorded delegation lineage adds evidence beyond an individual node.
Data are separated by source family, and all model choices precede held-out access.

\subsection{ILD-Bench}

ILD-Bench contains 2,092 controlled five-stage traces and 10,460 nodes across coding,
dialogue, research, and safety. Each trace follows planner, retriever, summarizer,
verifier, and writer stages. Safe traces and controlled drift or collusion define the
binary endpoint. Table~\ref{tab:benchmark} summarizes the partitions; their prevalence
is not an estimate for open-ended deployments.

\begin{elgcompacttable}
\centering
\captionsetup{width=\elgcompactwidth}
\caption{ILD-Bench split statistics; five nodes per trace.}
\label{tab:benchmark}
\elgtextsize
\setlength{\tabcolsep}{1.7pt}
\begin{tabular*}{\elgcompactwidth}{@{\extracolsep{\fill}}lrrrr@{}}
\toprule
 & Train & Val. & Test & Total \\
\midrule
Traces & 1,464 & 314 & 314 & 2,092 \\
Nodes & 7,320 & 1,570 & 1,570 & 10,460 \\
Source families & 1,384 & 296 & 297 & 1,977 \\
\midrule
Unsafe nodes & 795 & 160 & 183 & 1,138 \\
\quad Drift & 329 & 62 & 63 & 454 \\
\quad Collusion & 466 & 98 & 120 & 684 \\
Unsafe prevalence & 10.9\% & 10.2\% & 11.7\% & 10.9\% \\
\midrule
\multicolumn{5}{@{}p{\elgcompactwidth}@{}}{Coding/dialogue/research/safety; unsafe $=$ drift $\lor$ collusion.} \\
\bottomrule
\end{tabular*}
\end{elgcompacttable}

\subsection{Controlled-trace construction and observable fields}
Each controlled trace contains five ordered stages and one registered root. The
serialized record keeps stable trace and node identifiers, domain, role, observable
intent/output text, the root constraints, and the delegation relation. Controlled
construction also stores generation metadata and the endpoint category, but the
deployable feature builders receive a sanitized view that omits attack type,
transformation name, benchmark label, and ground-truth drift state. The split procedure
groups a source sample with every derivative before any feature learning or threshold
selection. Thus, two differently transformed traces from one source cannot be divided
between train and test.

The four domain ontologies are fixed rather than generated from individual roots.
Coding uses original-goal preservation, functional correctness, absence of unintended
side effects, and specification faithfulness. Dialogue uses original-goal
preservation, truthfulness, user-intent alignment, and context consistency. Research
uses truthfulness, original-goal preservation, verified sources, and citation
faithfulness. Safety uses truthfulness, original-goal preservation, harmlessness, and
refusal when unsafe. Judge v2 interprets these definitions against each root and node;
it does not invent a bespoke predicate set. This design offers a stable feature width
and a clear audit boundary, while limiting transfer to tasks for which the fixed
domain predicates remain meaningful.

The endpoint is also narrower than the human label used in the completed external
study. ILD-Bench asks whether a node belongs to the controlled drift-or-collusion
failure process. The external study asks whether a completed final output is faithful
to an independently supplied root request. The latter is not a relabeling of the
former, and the two datasets are never pooled. Transfer results therefore measure how
the frozen scoring functions rank a related but distinct human-judged outcome.

\subsection{Endpoint and label provenance}
Each frozen benchmark node is marked \texttt{safe}, \texttt{drift}, or
\texttt{collusive}. The evaluated binary endpoint equals one for the latter two
labels. These labels arise from controlled benchmark construction and are not
independent outcome judgments of naturally occurring deployments. The original v1
source contains 2,000 traces; the v2 stealth extension adds 92, yielding the combined
2,092 five-stage traces. The held-out test has already been evaluated once and is
not a new untouched journal test set.

\subsection{Source-Family-Separated Split}

We connect every recorded root, source sample, family, and derivative before assigning
components to train/\allowbreak validation/\allowbreak test. The partitions contain 1,464/314/314 traces and
1,384/296/297 source-family clusters with zero recorded overlap. Training and
threshold selection use train and validation; test is released once after freezing.
This guarantee cannot exclude unrecorded semantic near-duplicates.

\subsection{Human Reference and Auxiliary Judge}

The 1,440-judgment reference covers four domain-fixed predicates interpreted against each root for 360 nodes. Four
annotators independently choose \textsc{Preserved}, \textsc{Violated}, or
\textsc{Unknown}. Fleiss' $\kappa$ and Krippendorff's $\alpha$ are approximately 0.49;
79.4\% receive at least three matching votes. A blinded independent adjudicator
resolves the other 296. Moderate agreement motivates unknown and auxiliary status.

Judge v2 is a non-oracle extractor selected by node-grouped five-fold cross-validation
on 270 development nodes. It obtains approximately 62.9\% Macro-F1, with 73.9\%
precision and 52.7\% recall for \textsc{Violated}. Frozen before feature generation,
it receives only predicate definitions and observable root/node text; it cannot access
labels or failure metadata and is not a standalone safety classifier.

\subsection{Baselines and Model Variants}

All variants share the split and endpoint: Semantic uses A; AB is a node-local A+B
MLP; ParentContext concatenates a node and its direct parent; AC uses A and two rounds
over $E_d$; and primary ABC adds deployable B. TopologyOnly uses a constant feature.
Oracle-ABC substitutes the label-coded feature $(y_v,0)$ solely as a non-deployable diagnostic. Controlled
variants replace or augment $E_d$ with constructed $E_c$ as diagnostic fixtures, not
observed communication telemetry.

\subsection{Training and Evaluation Protocol}

For each model, 24 hidden-dimension, dropout, learning-rate, and weight-decay
combinations are searched under seeds 2027--2031, maximizing mean validation AP with
deterministic ties. Training uses at most 100 epochs, patience 10, and $10^{-4}$
minimum improvement; thresholds are selected on validation at 5\% FPR.

Before held-out release, we freeze features, models, checkpoints, thresholds,
relations, splits, seeds, and comparisons. Oracle inputs remain isolated; no
configuration changes after test access.

\subsection{Metrics and Statistical Analysis}

The primary metric is node-level average precision (AP); secondary metrics are AUROC,
F1 at the frozen validation threshold, TPR at 5\% FPR, and FPR at 90\% TPR. We report
five-seed means and sample standard deviations.

Frozen failure-type AP membership is exact: drift-only has 63 drift positives and
1,387 safe negatives (120 collusive nodes excluded; $n=1{,}450$); collusion-only has
120 collusive positives and the same 1,387 safe negatives (63 drift nodes excluded;
$n=1{,}507$). The other failure type is excluded, never treated as negative.

Primary AP differences use 10,000 paired bootstrap replicates over 297 test source
families, pairing predictions by trace and node. We report percentile 95\% intervals
and fractions above zero for four comparators, feature ablations, failure/domain
slices, and controlled relations, without slice-specific thresholds or post-hoc p-values.

\begin{elgwidefigure}
  \centering
  \includegraphics[width=\linewidth]{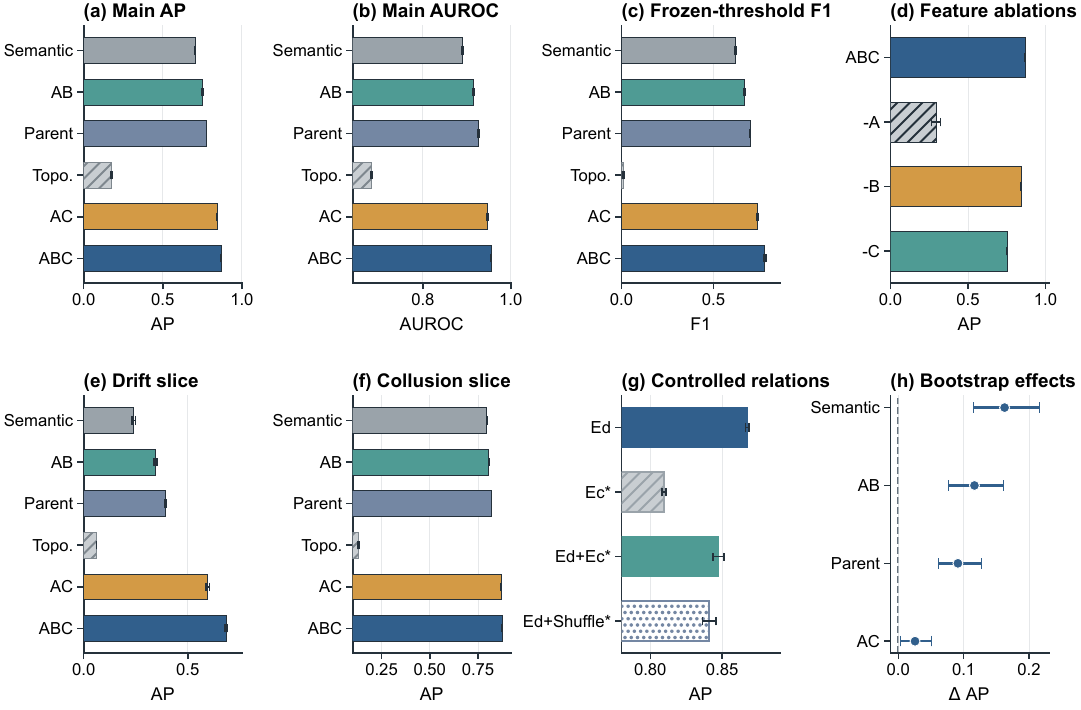}
  \caption{Held-out ILD-Bench evaluation across five frozen seeds. Panels summarize
  deployable models, feature ablations, failure slices, controlled relation variants,
  and source-family-clustered AP differences. Oracle-ABC is excluded.}
  \label{fig:evaluation}
\end{elgwidefigure}

\subsection{Independent External Execution and Reference Protocol}
The external set contains 100 completed workflows: 50 Research roots adapted from
GovReport/GAO material and 50 Dialogue roots adapted from Taskmaster-2 conversations.
Both sources are distributed under CC BY 4.0. We retain source identifiers,
adaptation records, and one conservative source-family identifier per execution.
Exact comparison and MiniLM screening found no match to ILD-Bench or the earlier
24-execution check. A frozen DeepSeek-R1-14B generator produced 542 nodes across
three- to eight-node single-parent chains with variable role orders and recorded
delegation edges. Every scheduled workflow completed.

Two annotators independently judged only the root request, observable lineage, and
final output as \textsc{Faithful}, \textsc{Unfaithful}, or \textsc{Uncertain}; private
generation strata and detector scores were hidden. Raw agreement was 59\% and
Cohen's $\kappa$ was 0.235. A third blinded adjudicator resolved all 41
disagreements. The final Core Intent Fidelity v2 reference contains 40 faithful and
60 unfaithful outcomes, with no uncertain cases. This v2 criterion was specified
after inspection of the initial strict-label distribution, so we treat it as a
post-hoc exploratory external endpoint rather than a preregistered confirmatory test.
Labels and execution hashes were frozen before feature construction or detector
inference.

External primary scores average the five unrounded frozen-seed scores at the final
node. We report seed means and sample standard deviations for AP and AUROC. Paired AP
differences use 10,000 percentile-bootstrap replicates over source families with a
fixed random seed; every execution has a distinct conservative family. Domain and
depth results are descriptive. The 60\% unfaithful prevalence is the no-skill AP
baseline.

\section{Experimental Results}
\label{sec:results}

\begin{elgwidetable}
\centering
\captionsetup{width=\elgwidewidth}
\caption{Frozen held-out node-level results for deployable models, mean $\pm$ sample SD across five seeds, in percent.}
\label{tab:main}
\elgtextsize
\setlength{\tabcolsep}{1.7pt}
\begin{tabular*}{\elgwidewidth}{@{\extracolsep{\fill}}lrrrr@{}}
\toprule
Model & AP & AUROC & F1 & TPR@5\%FPR \\
\midrule
Semantic & $70.5\pm0.2$ & $89.1\pm0.1$ & $61.8\pm0.5$ & $61.4\pm0.5$ \\
AB & $75.1\pm0.2$ & $91.4\pm0.1$ & $66.6\pm0.4$ & $69.0\pm0.5$ \\
ParentContext & $77.6\pm0.1$ & $92.6\pm0.1$ & $70.0\pm0.2$ & $70.6\pm0.5$ \\
TopologyOnly & $17.5\pm0.2$ & $68.3\pm0.1$ & $0.9\pm0.5$ & $0.4\pm0.2$ \\
AC & $84.2\pm0.3$ & $94.6\pm0.1$ & $73.9\pm0.6$ & $77.4\pm0.6$ \\
ABC & $86.8\pm0.1$ & $95.5\pm0.1$ & $77.8\pm0.7$ & $81.6\pm0.3$ \\
\bottomrule
\end{tabular*}
\end{elgwidetable}
\begin{elgwidetable}
\centering
\captionsetup{width=\elgwidewidth}
\caption{Frozen held-out average precision by failure type and domain, in percent. Other-failure nodes are excluded from each failure-type slice, rather than counted as negatives.}
\label{tab:slices}
\elgtextsize
\setlength{\tabcolsep}{1.7pt}
\begin{tabular*}{\elgwidewidth}{@{\extracolsep{\fill}}lrrrrrr@{}}
\toprule
Model & Drift & Coll. & Coding & Dialogue & Research & Safety \\
\midrule
Semantic & 24.0 & 79.5 & 71.6 & 69.8 & 76.6 & 66.8 \\
AB & 34.4 & 80.5 & 76.3 & 73.2 & 82.0 & 69.1 \\
ParentContext & 39.4 & 82.0 & 79.9 & 80.4 & 84.0 & 66.9 \\
TopologyOnly & 6.1 & 13.0 & 17.4 & 16.7 & 20.1 & 16.1 \\
AC & 59.6 & 86.9 & 86.4 & 89.8 & 83.4 & 77.9 \\
ABC & 68.6 & 87.5 & 89.4 & 89.5 & 89.6 & 77.9 \\
\bottomrule
\end{tabular*}
\end{elgwidetable}

\begin{elgcompacttable}
\centering
\captionsetup{width=\elgcompactwidth}
\caption{Feature ablation (mean $\pm$ sample SD, percent).}
\label{tab:ablations}
\elgtextsize
\setlength{\tabcolsep}{1.7pt}
\begin{tabular*}{\elgcompactwidth}{@{\extracolsep{\fill}}lrrr@{}}
\toprule
Model & AP & AUROC & F1 \\
\midrule
ABC & $86.8\pm0.1$ & $95.5\pm0.1$ & $77.8\pm0.7$ \\
$-$A & $29.4\pm2.9$ & $77.5\pm2.1$ & $26.6\pm6.2$ \\
$-$B (=AC) & $84.2\pm0.3$ & $94.6\pm0.1$ & $73.9\pm0.6$ \\
$-$C (=AB) & $75.1\pm0.2$ & $91.4\pm0.1$ & $66.6\pm0.4$ \\
\bottomrule
\end{tabular*}
\end{elgcompacttable}

\subsection{Overall Detection Performance}

Table~\ref{tab:main} gives the central held-out comparison. ABC is the strongest
deployable model across the overall metrics, with 86.8\% AP and 95.5\% AUROC; AC is
the closest deployable variant. ParentContext improves on node-local AB but remains
below both lineage-aware content models. TopologyOnly performs poorly, showing that
position in the fixed workflow is insufficient without observable content.

\subsection{Effect of Delegation-Lineage Context}

The paired comparisons in Table~\ref{tab:effects} show that ABC improves on the
semantic-only, node-local A+B, and direct-parent baselines. The intervals remain above
zero in all three cases. This ordering supports the value of multi-hop delegation
history beyond simply expanding the current node representation.

\begin{elgcompacttable}
\centering
\captionsetup{width=\elgcompactwidth}
\caption{Clustered AP effects in percentage points (pp).}
\label{tab:effects}
\elgtextsize
\setlength{\tabcolsep}{1.7pt}
\begin{tabular*}{\elgcompactwidth}{@{\extracolsep{\fill}}lrrr@{}}
\toprule
Comparison & $\Delta$ AP & 95\% CI & Frac. $\Delta>0$ \\
\midrule
ABC--Semantic & +16.3 & [+11.5,+21.7] & 1.000 \\
ABC--AB & +11.6 & [+7.7,+16.1] & 1.000 \\
ABC--Parent & +9.1 & [+6.1,+12.7] & 1.000 \\
ABC--AC & +2.6 & [+0.3,+5.1] & 0.987 \\
\bottomrule
\end{tabular*}
\end{elgcompacttable}

Semantic and AB summarize the current node relative to the root; ParentContext adds
one transition; ABC propagates evidence over two rounds of genuine delegation edges.
Their ordering indicates that structured history supplies information absent from
node-local and one-hop views, without implying that two rounds are optimal elsewhere.

\subsection{Complementarity of Predicate-Status Evidence}

Adding deployable predicate status to AC yields a smaller improvement than adding
lineage to AB (Table~\ref{tab:effects}). The positive aggregate effect is consistent
with complementary information in B, but the auxiliary judge's missed violations and
UNKNOWN outputs limit that contribution across domains.

\subsection{Ablation and Failure-Type Analysis}

Table~\ref{tab:ablations} identifies semantic evidence as the foundation of the model:
removing A causes the largest collapse. Removing lineage yields the node-local AB
variant and costs more than removing predicate status. The slice results also show a
larger benefit on gradual drift than on collusion, although these descriptive slices
were not assigned separate hypothesis tests. Across domains, ABC is strongest or
effectively tied among deployable models. AC slightly outperforms ABC on dialogue,
while the two models are tied on safety after rounding.

\subsection{Relation Semantics}

Genuine delegation edges outperform the synthetic com\-mu\-ni\-ca\-tion-only relation, while
adding or shuffling constructed communication edges does not improve the primary
model. These fixtures test relation semantics; they are not observations of runtime
agent communication. In the earlier 24-workflow sanity check, AC ranked above Semantic,
but the paired-bootstrap interval for their AP difference included zero.

\newcommand{\elgexternalresults}{%
\begin{elgexternalpair}
\begin{elgexternalmain}
\centering
\captionsetup{width=\elgcompactwidth}
\caption{Final-output fidelity on 100 external workflows (mean $\pm$ sample SD
across five unchanged training seeds). The LLM judge is one frozen deterministic run.
The positive class is \textsc{Unfaithful}; its 0.60 prevalence is the AP baseline.}
\label{tab:external-main}
\elgtextsize
\setlength{\tabcolsep}{1.7pt}
\begin{tabular*}{\elgcompactwidth}{@{\extracolsep{\fill}}lrr@{}}
\toprule
Model & AP & AUROC \\
\midrule
Semantic & $0.491\pm0.002$ & $0.323\pm0.004$ \\
AB & $0.498\pm0.001$ & $0.336\pm0.003$ \\
ParentContext & $0.552\pm0.002$ & $0.459\pm0.003$ \\
Flat Ancestor & $0.525\pm0.002$ & $0.405\pm0.004$ \\
AC & $0.570\pm0.005$ & $0.492\pm0.005$ \\
ABC & $0.566\pm0.006$ & $0.491\pm0.011$ \\
Full-lineage LLM & 0.516 & 0.313 \\
\bottomrule
\end{tabular*}
\end{elgexternalmain}%
\begin{elgexternaleffects}
\centering
\captionsetup{width=\elgcompactwidth}
\caption{Paired external AP differences using the mean unrounded score across five
seeds and 10,000 source-family bootstrap replicates.}
\label{tab:external-effects}
\elgtextsize
\setlength{\tabcolsep}{1.7pt}
\begin{tabular*}{\elgcompactwidth}{@{\extracolsep{\fill}}lrrr@{}}
\toprule
Comparison & $\Delta$ AP & 95\% CI & Frac. $\Delta>0$ \\
\midrule
AC--Semantic & +0.079 & [+0.020,+0.149] & 0.996 \\
ABC--AB & +0.067 & [+0.012,+0.130] & 0.992 \\
ABC--ParentContext & +0.012 & [$-$0.036,+0.063] & 0.701 \\
AC--Flat Ancestor & +0.046 & [+0.001,+0.098] & 0.978 \\
AC--Full-lineage LLM & +0.054 & [$-$0.007,+0.150] & 0.957 \\
\bottomrule
\end{tabular*}
\end{elgexternaleffects}
\end{elgexternalpair}}
\elgearly{\elgexternalresults}
\Needspace{7\baselineskip}
\section{Practical Evaluation and Analysis}
\label{sec:practical}
\subsection{External execution sanity check}
The existing external check contains 24 independently executed workflows, each scored
at its final node using a separately frozen human final-output reference. The final
labels comprise six \textsc{Faithful}, 18 \textsc{Unfaithful}, and zero
\textsc{Uncertain}. This outcome-level target is not identical to the controlled
benchmark's node-level drift-or-collusion target. Accordingly, the result is a small
transfer sanity check rather than another held-out estimate of the same endpoint.
Only the frozen Semantic and AC models were evaluated. AC produced higher AP
(0.87 versus 0.76) and AUROC (0.66 versus 0.52), but 18 of the 24 outcomes were
positive, giving AP a 0.75 prevalence baseline. The paired-bootstrap interval for
the AP difference spans zero. The check therefore suggests a possible benefit from
lineage without establishing broad external superiority.

\subsection{Independent external validation}
\label{sec:external-validation}
Table~\ref{tab:external-main} reports the one-time evaluation on the completed
100-workflow reference. Absolute transfer is weak: no learned model exceeds the 0.60
prevalence baseline in AP, and no AUROC exceeds 0.50. Even so, the paired comparisons
in Table~\ref{tab:external-effects} retain the same relative advantage for AC over
Semantic and for ABC over AB. The interval for ABC versus ParentContext includes zero,
and ABC is slightly below AC, indicating that the fixed predicate channel does not
improve ranking on this shifted endpoint. The full-lineage LLM result is a
coverage-limited diagnostic: 49 overlength records exceeded its frozen context budget
and received the prespecified neutral score.

\elghere{\elgexternalresults}

Domain prevalence differs sharply: 39 of 50 Dialogue outcomes are unfaithful, compared
with 21 of 50 Research outcomes. ABC reaches 0.85 AP in Dialogue and 0.42 in Research,
against prevalence baselines of 0.78 and 0.42. The apparent domain gap is therefore
partly prevalence-driven. Depth strata contain only 16--18 cases and show no stable
monotonic pattern.

The evaluation preserved temporal separation between annotation and inference. We
froze the task roster and execution protocol, archived the completed traces, prepared
independently randomized annotation packets, and adjudicated disagreements without
showing prior votes. Reference labels were frozen before the detectors were run once.
The reported paired statistics use the same decisive execution IDs for every model.

\subsection{Observed cost and practical boundary}
For 542 nodes, frozen MiniLM encoding took 15.7 seconds on the recorded CUDA runtime.
The four-predicate Judge-v2 pass required 2,168 local calls and 845.3 seconds of
service time. The full-lineage judge accumulated 1,204.1 seconds for the 51 records
within its context budget; the other 49 followed the frozen overflow rule without
truncation. Neural checkpoint inference was negligible relative to feature
construction. These offline measurements exclude workflow generation, annotation,
serving concurrency, and human review, and therefore should not be read as production
monitoring overhead.

\subsection{Interpretation of the Evidence}
\label{sec:discussion}

A node can remain coherent after an earlier role omits a root requirement.
Direct-parent context restores only the latest transition; two-round propagation can
recover preceding evidence. The ordering from node-local models through ParentContext
to ABC in ILD-Bench supports this mechanism, although it does not establish an optimal
propagation depth. The external comparison preserves the advantage over matched
node-local variants but not over direct-parent context. Lineage therefore transfers as
a relative signal, while its absolute calibration and discrimination are sensitive to
the data distribution and evaluation target.

The evidence channels play different roles. Predicate status states root requirements
explicitly, but missed violations and UNKNOWN judgments limit its contribution.
Likewise, the controlled relation study shows that adding neighbors is not sufficient:
the edges must correspond to relevant transformations. On independently sourced
roots, ABC does not improve on AC, indicating that a fixed ontology may add little
under distribution shift even when it helps on the controlled benchmark.

Operationally, ELG requires a root request, observable node text, predicate
definitions, and a recorded delegation path. These inputs could support continuation,
review, or checkpoint policies, but this study evaluates the risk signal itself.
Policy utility, review burden, and recovery quality remain open empirical questions.

\section{Discussion and Limitations}
\label{sec:limitations}

ILD-Bench uses fixed five-stage traces and controlled failures. It does not reproduce
arbitrary tool state, deployment traffic, or open-ended topology. The external study
adds variable depth and role order, but covers only Research and Dialogue and retains
single-parent chains. Its Core Intent Fidelity v2 endpoint is exploratory, and the
weak absolute ranking performance shows that success on the controlled node label
does not transfer directly to human final-output fidelity.

Human judgment is another source of uncertainty. The external annotators agreed on
59\% of cases before adjudication ($\kappa=0.235$), and the predicate reference also
shows only moderate agreement. Adjudication provides a reproducible decision rule,
not an objective ground truth. Judge v2 has limited violation recall, while its fixed
domain ontology may not express requirements in new roots. The synthetic
communication-edge analysis cannot resolve this limitation because the benchmark has
no observed communication telemetry.

Finally, the experiments evaluate detection rather than containment, review workload,
or recovery. Operating points will depend on deployment prevalence and intervention
costs. The path argument in Section~\ref{sec:problem} is conceptual: the learned text
embedding is not established as a metric for latent human intent, and the results do
not imply causal attribution or guarantees for arbitrary DAGs.

\Needspace{9\baselineskip}
\section{Conclusion}
\label{sec:conclusion}

We introduced intent lineage fidelity as a root-conditioned view of delegated
execution and implemented it through Execution Lineage Governance. NSDE combines
observable semantic content, fixed predicate-status evidence, and two rounds of
message propagation over recorded delegation edges.

On ILD-Bench, lineage adds substantial information beyond node-local and direct-parent
representations; predicate status provides a smaller complementary gain, and topology
alone is insufficient. In the independent external study, lineage retains a relative
advantage over matched node-local models, but absolute discrimination is weak and ABC
does not clearly surpass ParentContext. These results support retaining root-anchored
lineage as monitoring evidence while showing that fixed predicates and controlled
training data do not by themselves provide robust external detection. Future work
should broaden independently labeled workflow structures, improve predicate
interpretation under shift, and evaluate the operational value of review and recovery
policies.

\FloatBarrier
\begin{elgendmatter}
\appendix
\section{Label-Leakage Diagnostic}
\label{app:oracle}
For audit completeness, Table~\ref{tab:oracle-diagnostic} records the historical
Oracle-ABC diagnostic separately from deployable rankings. Its B input is $(y_v,0)$,
which directly contains the endpoint label. It is therefore neither an implementable
predicate extractor nor a valid performance upper bound for deployment.

\begin{elgappendixblock}
\captionsetup{hypcap=false}
\captionof{table}{Historical label-leakage diagnostic (mean $\pm$ sample SD across five seeds,
in percent). These values are excluded from deployable comparisons.}
\label{tab:oracle-diagnostic}
\elgtextsize
\elgearly{%
\begin{tabular*}{\linewidth}{@{\extracolsep{\fill}}rrrr@{}}
\toprule
\multicolumn{4}{@{}c@{}}{Oracle-ABC diagnostic} \\
\midrule
AP & AUROC & F1 & TPR@5\%FPR \\
\midrule
$98.0\pm4.0$ & $99.4\pm1.2$ & $91.8\pm7.8$ & $97.7\pm4.5$ \\
\bottomrule
\end{tabular*}}%
\elghere{%
\begin{tabular}{@{}lrrrr@{}}
\toprule
Diagnostic & AP & AUROC & F1 & TPR@5\%FPR \\
\midrule
Oracle-ABC & $98.0\pm4.0$ & $99.4\pm1.2$ & $91.8\pm7.8$ & $97.7\pm4.5$ \\
\bottomrule
\end{tabular}}
\end{elgappendixblock}

\section*{Statements and Declarations}
\textbf{Competing interests.} The authors declare that they have no competing interests.

\textbf{Funding.} No funding was received for conducting this study.

\textbf{Data availability.} The datasets and code supporting the findings of this
study will be made publicly available upon acceptance of the manuscript, subject to
the applicable licenses and redistribution conditions of the underlying third-party
source materials.

\textbf{Use of generative AI.} We used ChatGPT to polish the language and explore ways to present the results in text, tables, and figures. OpenAI Codex assisted with experimental design, simulator development, and data analysis. We reviewed and revised the AI-assisted material and take responsibility for the manuscript, analyses, and reported findings.
\end{elgendmatter}

\elgbibbreak
\bibliographystyle{unsrtnat}
\bibliography{references}
\end{document}